\documentclass[journal]{IEEEtran}

\usepackage{cite}
\usepackage{amsmath}
\usepackage{amssymb}
\usepackage{mathtools}
\usepackage{bm}
\usepackage{algorithm}
\usepackage{algorithmic}
\usepackage{amsthm}
\usepackage{booktabs}
\usepackage{graphicx}
\usepackage{multirow}
\usepackage{array}
\usepackage{epstopdf}

\newtheorem{assumption}{Assumption}
\newtheorem{proposition}{Proposition}
\newtheorem{remark}{Remark}

\newcommand{\R}{\mathbb{R}}
\newcommand{\E}{\mathbb{E}}
\newcommand{\Prob}{\mathbb{P}}
\newcommand{\Qrob}{\mathbb{Q}}
\newcommand{\KL}{{\mathcal{D}}_{\text{KL}}}
\newcommand{\tr}{\operatorname{tr}}

\newcommand{\tabincell}[2]{\renewcommand\arraystretch{0.9}\begin{tabular}{@{}#1@{}}#2\end{tabular}}

\begin{document}


\title{Path-Space Distributionally Robust Assessment of AGC Systems under Stochastic Excitations}


\author{
	Yiwei~Qiu,~\IEEEmembership{Member,~IEEE},
	Yi~Zhou,~\IEEEmembership{Member,~IEEE},
	Tao~Wu,~\IEEEmembership{Member,~IEEE},
	Yi~Lu,
	Shi~Chen,~\IEEEmembership{Member,~IEEE},
	Buxiang~Zhou,~\IEEEmembership{Member,~IEEE},
	and
	Kaigui~Xie,~\IEEEmembership{Fellow,~IEEE}
	
\thanks{Financial support came from the National Natural Science Foundation of China (52377116 and 52312076). \textit{(Corresponding author: Tao Wu)}}
\thanks{Y. Qiu, Y. Zhou, T. Wu, S. Chen, B. Zhou, and K. Xie are with the College of Electrical Engineering, Sichuan University, Chengdu 610065, China. Y. Lu is with the State Grid Sichuan Electric Power Company, Chengdu 610000, China.
(taowu.cq@163.com)}
}

\maketitle

\begin{abstract}
  Quantifying uncertainty in automatic generation control (AGC) in renewable power systems typically treats a prescribed stochastic input model as exact.
  However, model misspecification may distort renewable bias, persistence, and spatiotemporal dependence, causing conventional uncertainty quantification (UQ) to underestimate adverse outcomes. This paper develops a path-space distributionally robust UQ (DR-UQ) framework for assessing AGC performance under stochastic-process model uncertainty. An ambiguity set based on Kullback-Leibler (KL) divergence is defined over the probability laws of complete renewable power trajectories.
 The framework determines the worst-case expected performance, its dispersion under the same least-favorable law, and the associated adverse renewable drift.
  An efficient deterministic solution method is developed for linear-quadratic systems, together with an equivalent-covariance approximation for state-dependent and nonlinear diffusions.
 Case studies on a single-area system and the IEEE 118-bus two-area system show close agreement with Monte Carlo benchmarks. The results demonstrate that the framework can uncover and quantify model risk hidden by closely matched input statistics, providing a tractable trajectory-level stress-testing tool beyond conventional UQ.
\end{abstract}

\begin{IEEEkeywords}
Automatic generation control, distributionally robust uncertainty quantification, It\^{o} process, renewable power, stochastic differential equation
\end{IEEEkeywords}

\section*{Nomenclature}
\subsection{Abbreviations}
{\begin{IEEEdescription}[\IEEEusemathlabelsep\IEEEsetlabelwidth{SSSCPSS}]
		\addcontentsline{toc}{section}{Nomenclature}
		\item[ACF] Autocorrelation function
		\item[ACE] Area control error
		\item[CPS] NERC control performance standard
		\item[KL] Kullback-Leibler divergence
		\item[MCs] Monte Carlo simulation
		\item[SAF] Stochastic assessment function
\end{IEEEdescription}}

\subsection{Indices and Sets}
\begin{IEEEdescription}[\IEEEusemathlabelsep\IEEEsetlabelwidth{SSSCPSS}]
	\item[$i$, $j$] Indices of generators, buses, and random inputs
	\item[$m$, $l$] Indices of a control area and inter-area tie lines
	\item[$\cdot^\star$] Variable at the least-favorable case
	\item[$\mathcal T_m$] Tie lines incident on area $m$
	\item[$\mathcal{Q}_{\rho}$] Path-law ambiguity set of radius $\rho$
\end{IEEEdescription}

\subsection{Variables}
\begin{IEEEdescription}[\IEEEusemathlabelsep\IEEEsetlabelwidth{CPSSSSS}]
	\item[$\Delta f_m$, $\Delta \bm{f}$] Frequency deviation of area $m$ and its vector
	\item[$\Delta\bm P_{\text{g}}$] Governor output deviations
	\item[$\Delta\bm P_{\text{m}}$] Turbine mechanical power deviations
	\item[$\Delta\bm P_{\text{L}}$] Area load deviations
	\item[$\Delta\bm P_{\text{tie}}$] Tie-line deviations
	\item[$e_m,\bm e$] ACE of area $m$ and the ACE vector
	\item[$\bm u_{\text{a}}$, $\bm u_{\text{g}}$] Area and generator AGC commands
	\item[$\bm x_{\text{p}}$, $\bm x$] Physical and closed-loop state vectors
	\item[$\bm\xi$] Stochastic injection vectors
	\item[$\bm z$] $\triangleq[\bm x^{\mathrm{T}},\bm\xi^{\mathrm{T}}]^{\mathrm{T}}$, unified state vector
	\item[$\bar e_{m,k}$] Average ACE of area $m$ in window $k$
	\item[$\bm W_t$] Standard Wiener process
	\item[$\bar{\bm z}$, $\bm\Sigma$]
	Nominal mean and covariance of the states
	\item[$\mathcal R_\rho(J)$] Worst-case expected performance
\end{IEEEdescription}

\subsection{Functions and Probability Laws}
\begin{IEEEdescription}[\IEEEusemathlabelsep\IEEEsetlabelwidth{SSSCPSS}]
	\item[$\bm\mu_0(t,\bm\xi)$] Nominal renewable drift function
	\item[$\bm\sigma(t,\bm\xi)$] Renewable diffusion function
	\item[$\bm b_0(t,\bm z)$] Nominal drift of the augmented system
	\item[$\bm G(t,\bm z)$] Diffusion of the augmented system
	\item[$\bm v(t)$] Normalized drift perturbation
	\item[$\ell,g$] Running and terminal performance functions
	\item[$\mathcal S_{0,J}$] Nominal SAF for path functional $J$
	\item[$\mathcal M_\eta,\mathcal V_\eta$] Conditional exponential moment and its logarithmic value
	\item[$\Prob_0$, $\Qrob$, $\Qrob^v$] Nominal, alternative, and perturbed path laws
	\item[$\Qrob_s$] Exponentially tilted path law with parameter $s$

	\item[$\mathcal K(s)$, $\mathcal D(s)$] Cumulant generating function and tilted-law KL divergence

	\item[$\KL(\Qrob\|\Prob_0)$] KL divergence of $\Qrob$ from $\Prob_0$
\end{IEEEdescription}

\subsection{Parameters}
\begin{IEEEdescription}[\IEEEusemathlabelsep\IEEEsetlabelwidth{SSSSSSS}]
	\item[$\bm M$, $\bm D$, $\bm R$] Inertia, damping, and droop matrices
	\item[$\bm T_{\text{g}}$, $\bm T_{\text{t}}$] Governor and turbine time-constant matrices
	\item[$\bm{K}_{\text{P}}$, $\bm{K}_{\text{I}}$] Proportional and integral gain matrices
	\item[$\bm\Gamma$] Generator participation factor matrix
	\item[$T$, $T_1$, $T_2$] Assessment horizon and CPS1/CPS2 intervals
	\item[$\bm F$, $\bm f$, $\bm G$] Drift matrix, affine drift, and diffusion matrix of the linear augmented SDE model
	\item[$\bm H$, $\bm h$, $h_0$] Quadratic, linear, and scalar performance factors
	\item[$\bm S_\eta$, $\bm r_\eta$, $c_\eta$] Quadratic logarithmic assessment factors
	\item[$\rho$, $\eta$, $s$] KL radius, dual variable, and $s=1/\eta$
\end{IEEEdescription}

\subsection{Operators and Notation}
\begin{IEEEdescription}[\IEEEusemathlabelsep\IEEEsetlabelwidth{SSSSSSS}]
	\item[{$\E_{\Prob}[\cdot]$}] Expectation under probability law $\Prob$
	\item[$\text{Var}(\cdot)$] Variance
	\item[$\Qrob\ll\Prob_0$] $\Qrob$ is absolutely continuous with respect to $\Prob_0$
	\item[$\mathbf 1\{\cdot\}$] Indicator of an event
\end{IEEEdescription}

\section{Introduction}
\label{sec:intro}

\IEEEPARstart{A}{utomatic} generation control (AGC) balances net-load variations and restores area control error (ACE), system frequency, and scheduled power interchange \cite{Kundur1994,Shen2024StochasticAGC}. As renewable penetration increases, these quantities are increasingly affected by time-correlated stochastic excitations. Their assessment therefore depends not only on the 
marginal distribution but also on the 
spatiotemporal dependence of complete renewable power trajectories \cite{Hinojosa2025AGCUncertainty,Wang2024ProbabilisticFrequency,Li2019Frequency,Chen2019AGC}.

Substantial research has focused on modeling stochastic inputs in power systems. Continuous-time stochastic differential equations (SDEs) have been developed to reproduce Gaussian and non-Gaussian distributions \cite{Chen2019AGC,Li2019Frequency,WanJi2023SDE,Qiu2021AGCSDE}, describe nonstationary processes \cite{Qiu2020Stochastic,Wan2025StateSpace,Qiu2025Achieving}, and learn dynamic behavior from field data without prescribing specific drift or diffusion functions \cite{Xu2025NonparametricSDE}. Other approaches include nonparametric models \cite{Zhang2025PVUQ} and explicit representations of spatiotemporal correlations \cite{Adeen2021Correlated}.

Given a stochastic input model, power system uncertainty quantification (UQ) propagates its probability law through the system dynamics. Analytical SDE methods \cite{Ju2018Analytical,Chen2019AGC}, polynomial chaos \cite{Qiu2020Nonintrusive,Chen2024GPC}, and physics-informed surrogate models \cite{Ye2023PhysicsSGP,Wang2025ComprehensiveUQ} have been developed to reduce the computational cost of Monte Carlo simulation (MCs). These methods have been applied to transient stability assessment \cite{TanZhao2023Debiased}, frequency and AGC performance evaluation \cite{Wang2024ProbabilisticFrequency,Chen2019AGC}, spatiotemporal sensitivity analysis \cite{TanDekaZhao2025Sensitivity}, and rare-event assessment \cite{TanZhaoChen2025RareEvents}. Inverse UQ has also been studied for dynamic parameter calibration \cite{TanZhaoDuan2024Bayesian,TanZhaoChiang2025Bayesian} and simulation refinement \cite{Yao2025InverseUQ}.

Most existing studies, however, assume that the prescribed stochastic input model is exact. Once an SDE or another random process model has been identified, the probability law generated by that model is used directly in subsequent assessments. Model errors may nevertheless distort the bias, persistence, dispersion, and dependence of renewable-power trajectories. Consequently, AGC performance estimates may be inaccurate even when the fitted model closely reproduces the marginal input distribution. Reliable AGC assessment must therefore account for uncertainty in the stochastic process model itself.

In power system planning and operation, distributionally robust optimization (DRO) addresses probability-model uncertainty by optimizing over a set of plausible probability distributions. Most power system applications construct such ambiguity sets for finite-dimensional random variables using moments, Kullback-Leibler (KL) divergence, or Wasserstein distance \cite{Kuhn2025DRO,EsfahaniKuhn2018,Li2026AugmentedAmbiguity}. Applying these formulations to continuous-time AGC trajectories, however, requires fine temporal discretization. The resulting random-vector dimension increases with the temporal resolution, making the ambiguity set difficult to construct and the associated UQ problem expensive to solve.

These limitations lead to the following question: \emph{how far can an AGC assessment deteriorate when the fitted stochastic process is inaccurate?} To answer this question, this paper develops a path-space distributionally robust (DR)-UQ framework. Unlike existing studies that treat the prescribed stochastic process as exact, the proposed framework evaluates performance over a KL neighborhood of complete continuous-time path laws. The main contributions are as follows:

1) A path-space KL ambiguity set is constructed around the nominal renewable SDE to represent errors in the probability law of complete trajectories. Girsanov's theorem represents admissible probability-law changes through causal drift perturbations and relates their KL divergence to the normalized energy of the drift perturbation \cite{Dupuis2016PathSpace,Oksendal2003}. This formulation preserves spatiotemporal dependence without converting the continuous-time process into a high-dimensional random vector.

2) To evaluate the worst-case AGC performance, we formulate an optimization problem over trajectory probability laws and convert it into a deterministic problem using KL duality \cite{DupuisEllis1997} and the Feynman-Kac formula \cite{Oksendal2003}. It determines the worst-case expected performance, evaluates the  variance under the least-favorable law, and identifies the associated adverse renewable drift. Efficient  solution methods are developed for frequency, tie-line deviation, ACE, regulation effort, and CPS1 and CPS2 indices in linear and nonlinear systems.

3) The framework is validated on a single-area system and the IEEE 118-bus two-area system against MCs benchmarks. Tests with multidimensional Gaussian and non-Gaussian processes show that the method accurately evaluates the deterioration of AGC performance caused by model misspecification.

The remainder of this article is organized as follows. Section \ref{sec:model} presents the It\^{o} SDE model of the AGC system. Section \ref{sec:druq} develops the path-space DR-UQ framework, and Section \ref{sec:solution} presents the solution methods. Section \ref{sec:cases} reports the case studies. Finally, Section \ref{sec:conclusion} concludes the article.

\section{AGC System Model and Stochastic Assessment}
\label{sec:model}

\subsection{Multiarea AGC System under Stochastic Injections}

Consider a multiarea AGC system with $n_a$ control areas, $n_g$ participating generators, $n_l$ inter-area tie lines, and $n_r$ renewable sources. Its dynamics can be written as follows \cite{Chen2019AGC}:
\begin{gather}
	\bm T_{\text{g}}\Delta\dot{\bm P}_{\text{g}}
	=-\Delta\bm P_{\text{g}}-\bm R^{-1}\bm E_{\text{g}}^{\mathrm{T}}
	\Delta\bm f+\bm u_{\text{g}}, \label{eq:multi_governor}\\
	\bm T_{\text{t}}\Delta\dot{\bm P}_{\text{m}}
	=-\Delta\bm P_{\text{m}}+\Delta\bm P_{\text{g}}, \label{eq:multi_turbine}\\
	\bm M\Delta\dot{\bm f}
	=-\bm D\Delta\bm f+\bm E_{\text{g}}\Delta\bm P_{\text{m}}
	+\bm S_{\text{r}}\bm\xi-\Delta\bm P_{\text{L}}
	-\bm C_{\text{a}}\Delta\bm P_{\text{tie}}, \label{eq:multi_swing}
\end{gather}
where $\bm E_{\text{g}}\in\R^{n_a\times n_g}$ maps generators to areas; $\bm S_{\text{r}}\in\R^{n_a\times n_r}$ maps stochastic injections to area imbalances;  $\bm T_{\text{g}}$, $\bm T_{\text{t}}$, and $\bm R$ are governor, turbine, and droop parameters; $\bm M$ and $\bm D$ contain inertia and damping coefficients. The tie-line deviations
satisfy $\Delta\dot{\bm P}_{\text{tie}} =2\pi\bm T_{\text{l}}\bm C_{\text{a}}^{\mathrm{T}}\Delta\bm f$,
where $\bm C_{\text{a}}$ is the area-to-tie-line incidence matrix, and $\bm T_{\text{l}}$ contains synchronizing coefficients. 

The ACE of area $m$ is given by
\begin{gather}
	e_m=\sum\nolimits_{l\in\mathcal T_m}C_{\text{a},ml}\Delta P_{\text{tie},l}+\beta_m\Delta f_m. \label{eq:multi_tie_ace}
\end{gather}

A PI controller determines the area regulation command and allocates it among participating generators:
\begin{gather}
	\bm u_{\text{a}}(t)=-\bm{K}_{\text{P}}\bm{e}(t)-\bm{K}_{\text{I}}\bm\chi(t), \label{eq:pi_general}\\
	\bm u_{\text{g}}(t)=\bm\Gamma\bm u_{\text{a}}(t), \label{eq:allocation}
\end{gather}
where $\dot{\bm\chi}(t)=\bm e(t)$ is the integral of ACE; $\bm\Gamma\in\R^{n_g\times n_a}$ contains the generator participation factors, with $\bm 1^{\mathrm{T}}\bm\Gamma_{\cdot,m}=1$.

Let $\bm x_{\text{p}}$ collect the physical states in \eqref{eq:multi_governor}--\eqref{eq:multi_tie_ace}.
When detailed plant dynamics, actuator limits, and dead bands are included, the AGC dynamics can be expressed as:
\begin{align}
	\dot{\bm x}_{\text{p}}
	&=\bm f_{\text{p}}(t,\bm x_{\text{p}},\bm u_{\text{g}},
	\bm\xi), \ \text{and} \
	\bm e=\bm h_{\text{e}}(t,\bm x_{\text{p}}), \label{eq:general_agc}
\end{align}
where $\bm x=[\bm x_{\text{p}}^{\mathrm{T}},\bm\chi^{\mathrm{T}}]^{\mathrm{T}}$. Substituting \eqref{eq:pi_general}--\eqref{eq:allocation} into \eqref{eq:general_agc} gives the closed-loop model, denoted compactly as:
\begin{align}
	\dot{\bm x}(t)=
	\bm f_{\text{x}}\!\left(t,\bm x(t),\bm\xi(t)\right). \label{eq:xmodel_general}
\end{align}

\subsection{It\^{o} Process Model for AGC Systems under Uncertainty}

Stochastic renewable power injections can be represented by the following It\^{o} SDE \cite{Chen2019AGC,Qiu2020Nonintrusive}:
\begin{align}
	d\bm\xi(t)=\bm\mu_0\!\left(t,\bm\xi(t)\right)dt
	+\bm\sigma\!\left(t,\bm\xi(t)\right)d\bm W_t, \label{eq:renewable_sde}
\end{align}
where $\bm\mu_0:\R_+\times\R^{n_r}\rightarrow\R^{n_r}$ and  $\bm\sigma:\R_+\times\R^{n_r}\rightarrow\R^{n_r\times n_w}$ are drift and diffusion functions; $\bm W_t\in\R^{n_w}$ is a standard Wiener process. The drift governs the evolution of the conditional mean and temporal persistence, while the diffusion determines the local variability and dependence among stochastic sources.

Equation \eqref{eq:renewable_sde} can represent both Gaussian and non-Gaussian injections \cite{Chen2019AGC,Li2019Frequency,WanJi2023SDE}. In particular, state-dependent diffusion can reproduce bounded, skewed, and heavy-tailed marginal distributions \cite{Chen2019AGC,Li2019Frequency,WanJi2023SDE,Qiu2021AGCSDE}. 

Define the combined state as $\bm z=[\bm x^{\mathrm{T}},\bm\xi^{\mathrm{T}}]^{\mathrm{T}}\in\R^{n_z}$. Combining \eqref{eq:xmodel_general}--\eqref{eq:renewable_sde} gives the SDE model for the complete AGC system, denoted in vector form:
\begin{align}
	d\bm z(t)=\bm b_0(t,\bm z(t))dt
	+\bm G(t,\bm z(t))d\bm W_t, \label{eq:zmodel}
\end{align}
where $\bm b_0=
[	\bm f_{\text{x}}^{\mathrm{T}},
	\bm\mu_0^{\mathrm{T}}
]^{\mathrm{T}}$, and $\bm G=[\bm 0_{n_x\times n_w}^{\mathrm{T}},
	\bm\sigma^{\mathrm{T}}]^{\mathrm{T}}$.

We denote a complete trajectory of \eqref{eq:zmodel}  by $\omega=\{\bm z(t):0\le t\le T\}$. The nominal path law induced by the prescribed drift, diffusion, and initial state is denoted by $\Prob_0$. Because it it is defined on an infinite-dimensional path space, $\Prob_0$  preserves the temporal ordering and persistence of renewable excitations and AGC deviations, which cannot be exactly parameterized in a finite-dimensional space.

\subsection{Stochastic Assessment Functions}
\label{sec:saf_definition}

Let $\bm y(t)=\bm h_y(t,\bm z(t))$ collect the quantities of interest, such as frequency, tie-line deviation, ACE, and generator regulation. 
A scalar AGC assessment may depend on the complete trajectory,
including terminal, time-averaged, and event-based quantities.
An additive assessment functional thus follows
\begin{align}
	J_{t,T}=\int_t^T\ell(\tau,\bm z(\tau))d\tau+g(\bm z(T)), \label{eq:J}
\end{align}
where $\ell$ and $g$ are the running and terminal functions, respectively. Window-based and other path-dependent quantities can be represented by adding the required integrals to \eqref{eq:zmodel}.

Under the nominal stochastic input model, the stochastic assessment function (SAF) is the conditional expectation:
\begin{align}
\mathcal S_{0,J}(t,\bm z) = \mathbb E_{t,\bm z}^{\mathbb P_0} \left[J_{t,T}\right]. \label{eq:nominal_saf}
\end{align}
Two important AGC assessment quantities are given below.

\subsubsection{CPS1, one-minute ACE-frequency correlation}
\label{sec:cps1_definition}

For area $m$, define the average of a signal $r(t)$ over an interval of length $T_1$ ending at time $t$ as
\begin{align}
\langle r\rangle_{T_1,t}
=\frac{1}{T_1}\int_{t-T_1}^{t}r(\tau)d\tau. \label{eq:cps1_averages}
\end{align}

The CPS1 quantity is the expected product of the averaged ACE and frequency deviation:
\begin{align}
	S_{1,m}(t)=\E\!\left[
	\langle e_m\rangle_{T_1,t}
	\langle\Delta f_m \rangle_{T_1,t}\right], \label{eq:cps1_corr}
\end{align}
where $T_1$ is conventionally 1 min. 
This covariance-like  measure indicates whether the ACE of an area adversely affects the interconnection frequency over the averaging interval. 

\subsubsection{CPS2, ten-minute ACE compliance probability}
\label{sec:cps2_definition}

Although CPS2 has been replaced in the current standard \cite{NERC2021BalancingFrequency}, it remains a useful benchmark for event-probability assessment.
For an interval of length $T_2$ beginning at $t_k$, define
\begin{align}
	\bar e_{m,k}=\frac{1}{T_2}\int_{t_k}^{t_k+T_2}e_m(t)dt. \label{eq:cps2_window}
\end{align}

The CPS2 criterion for area $m$ is
\begin{align}
	\Prob\{|\bar e_{m,k}|\le L_{T_2,m}\}\ge0.90, \label{eq:cps2_criterion}
\end{align}
where $T_2$ is conventionally 10 min and $L_{T_2,m}$ is the threshold. The observed pass rate over $N_w$ windows is
\begin{align}
	\text{CPS2}_m=\frac{1}{N_{\text{w}}}\sum\nolimits_{k=0}^{N_{\text{w}}-1}
	\mathbf 1\{|\bar e_{m,k}|\le L_{T_2,m}\}. \label{eq:cps2}
\end{align}

For later use, define
\begin{align}
	\mathcal A_{m,k}=\{|\bar e_{m,k}|>L_{T_2,m}\} \label{eq:cps2_event}
\end{align}
as the violation event in window $k$. 

Existing SDE-based UQ methods can evaluate these SAFs efficiently when the input model \eqref{eq:renewable_sde} is assumed to be exact. In contrast, this work evaluates how these quantities deteriorate when the path law is uncertain; see Section \ref{sec:druq}.

\section{Path-Space KL-Based UQ under Ambiguous Stochastic Process Injections }
\label{sec:druq}

\subsection{Path-Space KL Set to Describe Model Misspecification}
\label{sec:klset}

The nominal renewable SDE \eqref{eq:renewable_sde} may be inaccurate, and its error may vary over time. Such errors can change renewable bias and persistence and thereby affect the complete 
AGC trajectory. We represent these errors by changing \eqref{eq:zmodel} to
\begin{align}
d\bm{z}(t)&=\left[\bm{b}_0(t,\bm{z}(t))
+\bm{G}(t,\bm{z}(t))\bm{v}(t)\right]dt \notag\\
&\quad+\bm{G}(t,\bm{z}(t))d\bm{W}_t^{v}, \label{eq:perturbed}
\end{align}
where $\bm{v}(t)\in\R^{n_w}$ is a causal normalized drift perturbation; 
$\bm{W}_t^{v}$ is a Wiener process under $\Qrob^{v}$; and $\Qrob^{v}$
denotes the path law induced by the perturbed dynamics in \eqref{eq:perturbed}.

\begin{assumption}
\label{ass:girsanov}
The normalized drift perturbation $\bm v(t)$
is progressively measurable with respect to the filtration
generated by $\bm W_t$ and satisfies Novikov's condition:
\begin{align}
	\E_{\Prob_0}\!\left[\exp\left( \frac{1}{2} \int_0^T \Vert \bm{v}(t) \Vert_2^2 dt \right) \right] < \infty. \label{eq:novikov}
\end{align}
The diffusion matrix $\bm{\sigma}$ is also assumed to have full row rank at all reachable interior states over the assessment horizon.

\end{assumption}

Assumption \ref{ass:girsanov}  is generally satisfied when each renewable source retains nonzero stochastic variability and the fluctuations across sources are not perfectly dependent \cite{Chen2019AGC,Qiu2021AGCSDE,WanJi2023SDE}.

Under Assumption \ref{ass:girsanov}, Girsanov's theorem gives the likelihood ratio, namely the \emph{Radon-Nikodym derivative}, between the perturbed and nominal path laws \cite{Oksendal2003}:
\begin{align}
	\frac{d\Qrob^v}{d\Prob_0}
	=\exp\left(\int_0^T \bm{v}^{\mathrm{T}}(t)d\bm{W}_t
	-\frac{1}{2}\int_0^T \|\bm{v}(t)\|_2^2dt\right), \label{eq:rn}
\end{align}
where $d\Qrob^v/d\Prob_0$ measures how the likelihood of each complete trajectory changes under the perturbed model.
 
Then, we can use the \emph{KL divergence} to describe the expected logarithmic likelihood ratio under the perturbed path law: 
\begin{align}
	\KL(\Qrob^{v}\|\Prob_0)
	=\E_{\Qrob^v}\left[\log ({d\Qrob^v}/{d\Prob_0}) \right]. \label{eq:kldef}
\end{align}

Using $d\bm W_t=d\bm W_t^v+\bm v(t)dt$ in \eqref{eq:rn} 
gives
\begin{align}
	\KL(\Qrob^{v}\|\Prob_0)
	=\frac{1}{2}\E_{\Qrob^{v}}\int_{0}^{T}
	\|\bm{v}(t)\|_2^2dt, \label{eq:klenergy}
\end{align}
\noindent
where $\min\limits_{\bm{v}:\bm{G}\bm{v}=\Delta\bm{b}} \|\bm{v}\|_2^2 =   \Delta\bm{b}^{\mathrm{T}} [\bm{G}\bm{G}^{\mathrm{T}}]^{\dagger}\Delta\bm{b}$. 
Thus, the path-space KL divergence equals the expected normalized energy of the drift perturbation \cite{Oksendal2003,Dupuis2016PathSpace}.

We now define the ambiguity set as all admissible perturbed path laws within a KL radius $\rho$ of the nominal law:
\begin{align}
	\mathcal Q_{\rho}
	=\left\{\Qrob^{v}:\KL(\Qrob^{v}\|\Prob_0)\le \rho\right\}. \label{eq:ambiguity}
\end{align}

\begin{remark}
	The set in \eqref{eq:ambiguity} has the same KL-ball form as conventional DRO, but its elements are probability laws of complete continuous-time trajectories rather than distributions of finite-dimensional random variables.
\end{remark}

Each admissible perturbation $\bm v$ satisfying Assumption  \ref{ass:girsanov} and the KL budget in \eqref{eq:ambiguity} induces a perturbed path law  $\mathbb{Q}^v \in \mathcal Q_{\rho}$,
and vice versa 
\cite{Oksendal2003,DupuisEllis1997}.
Also note that because $\bm v$ may depend on time and state, $\mathcal Q_{\rho}$ includes nonlinear and time-varying processes. Restricting $\bm v$ to a constant form would therefore cover only a parametric subset.

\subsection{Distributionally Robust SAF and Its Evaluation}

The objective of this study is to determine the worst-case SAF under process model misspecification. For a path functional $J$, the worst case is represented by the largest expectation under an admissible path law in $\mathcal Q_{\rho}$, as
\begin{align}
\mathcal R_{\rho}(J)
=\sup\nolimits_{\Qrob\in\mathcal Q_{\rho}}\E_{\Qrob}[J], \label{eq:robustJ}
\end{align}
where $J$ may be any exponentially integrable functional of the form \eqref{eq:J}.

Direct evaluation of (\ref{eq:robustJ}) requires optimization over probability laws. Luckily, the Gibbs variational identity \cite{DupuisEllis1997} provides a computable representation:
\begin{align}
	\eta\log\E_{\Prob_0}\!\left[\exp\left(\frac{J}{\eta}\right)\right]
	=\sup_{\Qrob\ll\Prob_0}
	\left\{\E_{\Qrob}[J]-\eta\KL(\Qrob\|\Prob_0)\right\}, \label{eq:gibbs}
\end{align}
where $\eta>0$; $\Qrob\ll\Prob_0$ 
denotes an alternative path law absolutely continuous with respect to $\Prob_0$.

Introducing $\eta$ as the Lagrange multiplier for \eqref{eq:ambiguity} yields
\begin{align}
	\mathcal R_{\rho}(J)
	=\inf_{\eta>0}\left\{\eta\rho+\eta\log\E_{\Prob_0}\left[\exp\left({J}/{\eta}\right)\right]\right\}, \label{eq:dual}
\end{align}
provided that the exponential moment is finite. 

For each fixed $\eta$, the exponential tilting implicit in 
\eqref{eq:dual} defines an adverse path law, 
giving greater weight to trajectories with large $J$. The parameter $\eta$ controls the penalty for departing from the nominal law, and the outer minimization selects $\eta$ within the KL budget $\rho$. The original optimization over path laws is therefore reduced to a scalar search.

The remaining task is to solve \eqref{eq:dual} for fixed $\eta$.  
Introduce the infinitesimal generator of the nominal SDE for any $\varphi(t,\bm z) \in C^{1,2}$ as \cite{Oksendal2003}:
\begin{align}
	\mathcal L_0\varphi
	=\bm b_0^{\mathrm{T}}(t,\bm z)\nabla_{\bm z}\varphi
	+{1}/{2}\tr\!\left[\bm A(t,\bm z)
	\nabla_{\bm z}^{2}\varphi\right], \label{eq:generator}
\end{align}
where $\bm A =\bm G\bm G^{\mathrm{T}}$. The operator $\mathcal L_0$ provides the local-time evolution of $\varphi(t,\bm z) $ \cite{Oksendal2003}.

For a fixed $\eta>0$, the conditional exponential assessment from state $\bm z$ at time $t$ can be described by
\begin{gather}
	\mathcal M_{\eta}(t,\bm{z})
	=\E_{t,\bm{z}}^{\Prob_0}\!\left[
	\exp\left({J_{t,T}}/{\eta}\right)\right] \label{eq:Meta}, 
\end{gather}
where  $\E_{t,\bm{z}}^{\Prob_0}[\cdot]$ conditions on $\bm z(t)=\bm z$. 

Applying the Feynman-Kac formula to \eqref{eq:Meta} gives the following second-order PDE \cite{Oksendal2003}:
\begin{gather}
	-{\partial \mathcal M_{\eta}}/{\partial t}
	=\mathcal L_0 \mathcal  M_{\eta}+ \ell(t,\bm{z})/\eta \cdot \mathcal M_{\eta} \label{eq:FKM}
\end{gather}
with terminal condition $\mathcal M_{\eta}(T,\bm{z})=\exp\left({g(\bm{z})}/{\eta}\right).$

For ease of 
computation, define the logarithmic assessment
\begin{align}
	\mathcal V_{\eta}(t,\bm{z})=\eta\log \mathcal  M_{\eta}(t,\bm{z}), \label{eq:Vdef}
\end{align}
which has the same physical unit as $J$. Substituting \eqref{eq:Vdef} into the Feynman-Kac formula \eqref{eq:FKM} gives
\begin{align}
	-\frac{\partial \mathcal V_{\eta}}{\partial t}
	&=\ell(t,\bm{z})+\bm{b}_0^{\mathrm{T}}(t,\bm{z})
	\nabla_{\bm{z}} \mathcal V_{\eta}  +\frac{1}{2}\tr\left[\bm{A}(t,\bm{z})
	\nabla_{\bm{z}}^2 \mathcal V_{\eta}\right] \notag\\
	&\quad+\frac{1}{2\eta}\nabla_{\bm{z}} \mathcal  V_{\eta}^{\mathrm{T}}
	\bm{A}(t,\bm{z})
	\nabla_{\bm{z}} \mathcal V_{\eta} \label{eq:HJ}
\end{align}
with terminal condition $	\mathcal V_{\eta}(T,\bm{z})=g(\bm{z})$.
The final term in \eqref{eq:HJ} represents drift ambiguity and determines the least-favorable drift derived in Section \ref{sec:least}.

Equation \eqref{eq:HJ} applies to general nonlinear models. For linear dynamics, constant diffusion, and quadratic performance functions, it reduces exactly to Riccati ODEs; for nonlinear cases, an approximation  is presented in Section \ref{sec:nonlinear_solver}.

\subsection{Linear-Quadratic Specialization and Worst-Case Statistics}
\label{sec:riccati}

Near a scheduled trajectory, the augmented AGC model can be linearized as
\begin{align}
	d\bm z(t)=\left[\bm F(t)\bm z(t)+\bm f(t)\right]dt
	+\bm G(t)d\bm W_t. \label{eq:linear_zmodel}
\end{align}
Here, $\bm F(t)$ is the Jacobian of the augmented drift; $\bm f(t)$ contains the affine offset and deterministic inputs; and $\bm G(t)$ is the state-independent diffusion. 

Consider the quadratic running and terminal functions
\begin{gather}
	\ell(t,\bm z)=\bm z^{\mathrm{T}}\bm H(t)\bm z
	+2\bm h^{\mathrm{T}}(t)\bm z+h_0(t), \label{eq:ell}\\
	g(\bm z)=\bm z^{\mathrm{T}}\bm H_T\bm z
	+2\bm h_T^{\mathrm{T}}\bm z+h_{T,0}. \label{eq:g}
\end{gather}
This form covers frequency, tie-line, and ACE deviations, as well as quadratic regulation costs. It is a tractable specialization of the general SAFs in Section \ref{sec:saf_definition}.

\subsubsection{Riccati ODEs for evaluating worst-case SAFs}
Under the linear-quadratic setting, \eqref{eq:HJ} 
preserves
the quadratic dependence on the system state. The solution therefore
takes the form
\begin{align}
	\mathcal   V_{\eta}(t,\bm{z})=\bm{z}^{\mathrm{T}}\bm{S}_{\eta}(t)\bm{z}+2\bm{r}_{\eta}^{\mathrm{T}}(t)\bm{z}+c_{\eta}(t), \label{eq:quadraticV}
\end{align}
where $\bm{S}_{\eta}$ is symmetric; $\bm{r}_{\eta}$ is a vector; and $c_{\eta}$ is a scalar. We have the following result, with the proof given in Appendix \ref{app:riccati_derivation}.

\begin{proposition}
	\label{prop:riccati}
	Suppose Assumption \ref{ass:girsanov} holds and the following backward ODEs remain bounded on $[0,T]$:
	\begin{gather}
		\hspace{-15pt}-\dot{\bm{S}}_{\eta}
		=\bm{H}+\bm{F}^{\mathrm{T}}\bm{S}_{\eta}+\bm{S}_{\eta}\bm{F}
		+({2}/{\eta})\bm{S}_{\eta}\bm{G}\bm{G}^{\mathrm{T}}\bm{S}_{\eta}, \label{eq:Sode}
		\\
		\hspace{-15pt}-\dot{\bm{r}}_{\eta}
		=\bm{h}+\bm{F}^{\mathrm{T}}\bm{r}_{\eta}+\bm{S}_{\eta}\bm{f}
		+({2}/{\eta})\bm{S}_{\eta}\bm{G}\bm{G}^{\mathrm{T}}\bm{r}_{\eta}, \label{eq:rode}
		\\
		-\dot c_{\eta}
		=h_0+2\bm{r}_{\eta}^{\mathrm{T}}\bm{f}+\tr(\bm{G}\bm{G}^{\mathrm{T}}\bm{S}_{\eta})
		+({2}/{\eta})\bm{r}_{\eta}^{\mathrm{T}}\bm{G}\bm{G}^{\mathrm{T}}\bm{r}_{\eta}, \label{eq:code}
	\end{gather}
	with terminal conditions
		$\bm{S}_{\eta}(T)=\bm{H}_T$, $\bm{r}_{\eta}(T)=\bm{h}_T$, and  $c_{\eta}(T)=h_{T,0}$. 
	
		For a deterministic initial state $\bm{z}(0)=\bm{z}_0$, we have
	\begin{align}
		\hspace{-3pt}\eta\log\E_{\Prob_0}\left[\exp\left({J}/{\eta}\right)\right]
		=\bm{z}_0^{\mathrm{T}}\bm{S}_{\eta}(0)\bm{z}_0+2\bm{r}_{\eta}^{\mathrm{T}}(0)\bm{z}_0+c_{\eta}(0).  \hspace{-3pt} \label{eq:Psi}
	\end{align}
	The worst-case SAF is therefore
	\begin{align}
		\mathcal R_{\rho}(J)
		=\inf_{\eta>0}\left[
		\eta\rho+\bm{z}_0^{\mathrm{T}}\bm{S}_{\eta}(0)\bm{z}_0+2\bm{r}_{\eta}^{\mathrm{T}}(0)\bm{z}_0+c_{\eta}(0)
		\right]. \label{eq:mainresult}
	\end{align}
\end{proposition}


Equation \eqref{eq:Sode} is named a \emph{matrix Riccati ODE} because it contains the quadratic matrix term $\bm S_\eta\bm G\bm G^{\mathrm{T}}\bm S_\eta$.

\subsubsection{Reconstructing statistics under the least-favorable law}

In addition to the worst-case mean in \eqref{eq:mainresult}, the dispersion of $J$ can be evaluated under the same least-favorable law.

The cumulant generating function under the nominal law is
\begin{align}
	\mathcal K(s)=\log \E_{\Prob_0}[\exp(sJ)],\ s>0. \label{eq:cgf}
\end{align}

The corresponding exponentially tilted law is
\begin{align}
	{d\Qrob_s}/{d\Prob_0}
	=\exp\left(sJ- \mathcal K(s)\right). \label{eq:tilted_measure}
\end{align}

Its mean and variance can thus be obtained
 \cite{DupuisEllis1997}:
\begin{gather}
	\E_{\Qrob_s}[J]=\mathcal K'(s), 
	\ \text{Var}_{\Qrob_s}(J)= \mathcal K''(s). \label{eq:tilted_var}
\end{gather}

When the KL constraint is active, $s^\star=1/\eta^\star$ defines the least-favorable law $\Qrob_{s^\star}$. Substituting $s^\star$ into \eqref{eq:tilted_var} yields the corresponding mean and variance.

\subsection{Recovering the Least-Favorable Drift}
\label{sec:least}

The robust SAF quantifies the possible deterioration in AGC performance.
The associated drift identifies 
sources and forms of model misspecification that contribute most to the deterioration.

At each time and state, the drift-ambiguity term in \eqref{eq:HJ} can be written as
\begin{gather}
	\sup\nolimits_{\bm{v}\in\R^{n_w}}
	\left\{\bm{v}^{\mathrm{T}}\bm{G}^{\mathrm{T}}
	\nabla_{\bm{z}} \mathcal  V_{\eta}
	-\frac{\eta}{2}\|\bm{v}\|_2^2\right\}, \label{eq:localmax}
\end{gather}
and its maximizer gives the least-favorable drift perturbation:
\begin{align}
	\bm{v}_{\eta}^{\star}(t,\bm{z})
	=\frac{1}{\eta}\bm{G}^{\mathrm{T}}\nabla_{\bm{z}} \mathcal  V_{\eta}(t,\bm{z})
	=\frac{2}{\eta}\bm{G}^{\mathrm{T}}\left[\bm{S}_{\eta}(t)\bm{z}+\bm{r}_{\eta}(t)\right]. \label{eq:vstar}
\end{align}

For the linear-quadratic case, \eqref{eq:vstar} is affine:
\begin{gather}
	\bm{v}_{\eta}^{\star}(t,\bm{z})
	=\bm{K}_{v,\eta}(t)\bm{z}+\bm{k}_{v,\eta}(t), \label{eq:affine_v}
\end{gather}
where $\bm{K}_{v,\eta}(t)={2}/{\eta}\bm{G}^{\mathrm{T}}(t)\bm{S}_{\eta}(t)$; $\bm{k}_{v,\eta}(t)={2}/{\eta} \bm{G}^{\mathrm{T}}(t)\bm{r}_{\eta}(t)$.
Here, $\bm k_{v,\eta}$ is the time-varying bias component of the drift perturbation, and $\bm K_{v,\eta}\bm z$ represents its state-dependent component. 

The resulting least-favorable drift is therefore $\bm{b}_0+ \bm{G} \bm{v}^\star_\eta$, and the corresponding process follows
\begin{align}
	d\bm{z}(t)&=\left[\bm{F}(t)\bm{z}(t)+\bm{f}(t)
	+\bm{G}(t)\bm{v}_{\eta^{\star}}^{\star}(t,\bm{z}(t))\right]dt \notag\\
	&\quad+\bm{G}(t)d\bm{W}_t^{\star}. \label{eq:wcprocess}
\end{align}

\subsection{Applying the Path-Space KL Assessment to CPS1/CPS2}

\subsubsection{CPS1}

Replacing the nominal expectation in \eqref{eq:cps1_corr}  with the largest value over the ambiguity set gives
\begin{align}
S_{1,m,\rho}^{+}(t)
=\sup\nolimits_{\Qrob\in\mathcal Q_{\rho}}
\E_{\Qrob}\!\left[\langle e_m\rangle_{T_1,t}
\langle\Delta f_m \rangle_{T_1,t}\right]. \label{eq:robust_cps1}
\end{align}
\noindent

Two integrals for ACE and frequency convert the product in \eqref{eq:robust_cps1} into a terminal quadratic function, so the linear-quadratic solver applies when its exponential moment is finite.

\subsubsection{CPS2}

For the violation event $\mathcal A_{m,k}$ defined in \eqref{eq:cps2_event}, let
\begin{align}
	p_{0,m,k}=\Prob_0(\mathcal A_{m,k}), \
	q_{m,k}=\Qrob(\mathcal A_{m,k}). \label{eq:cps2_probabilities}
\end{align}

Mapping each trajectory to the indicator $\mathbf 1 \{ \mathcal A_{m,k} \}$ yields Bernoulli distributions with probabilities $p_{0,m,k}$ and $q_{m,k}$. By the data-processing inequality, this binary mapping cannot increase KL divergence \cite{CoverThomas2006}. Therefore,
\begin{align}
	d_{\text{B}}(q_{m,k}\|p_{0,m,k})
	\le \KL(\Qrob\|\Prob_0)\le\rho, \label{eq:cps2_data_processing}
\end{align}
where $d_{\text{B}}$ is the Bernoulli KL divergence, as
\begin{align}
	d_{\text{B}}(q\|p)=q\log({q}/{p})
	+(1-q)\log[(1-q)/(1-p)]. \label{eq:bern_kl}
\end{align}

The violation probability under any admissible path law is thus bounded by
\begin{align}
	p_{\rho,m,k}^{+}=\max_{q\in[p_{0,m,k},1]}q, \ \text{s.t.}\
	d_{\text{B}}(q\|p_{0,m,k})\le\rho. \label{eq:cps2_robust_p}
\end{align}

For a single stationary window, the robust lower bound on the compliance probability is
\begin{align}
	\text{CPS2}_{\rho,m}^{-}=1-p_{\rho,m}^{+}. \label{eq:cps2_robust}
\end{align}
For nonstationary windows, a conservative lower bound on the expected pass rate is given by $1-N_{\text{w}}^{-1}\sum_k p_{\rho,m,k}^{+}$. The nominal probabilities $p_{0,m,k}$ may be obtained using any established SAF estimator, after which \eqref{eq:cps2_robust_p} provides a scalar KL-based adjustment for model uncertainty.

\section{Computational Procedures}
\label{sec:solution}

This section presents two procedures for path-space DR-UQ. Section \ref{sec:exact_solver} gives an exact method for linear-quadratic models with constant diffusion, while Section \ref{sec:nonlinear_solver} extends the method to state-dependent or nonlinear diffusion using a sigma-point equivalent-covariance approximation.

\subsection{Evaluating Constant Diffusion and Linear-Quadratic Cases}
\label{sec:exact_solver}

For a fixed $\eta>0$, define the initial log-exponential assessment obtained from \eqref{eq:Psi} as
\begin{align}
	\Psi(\eta)
	&\triangleq \mathcal V_\eta(0,\bm z_0) =\bm z_0^{\mathrm T}\bm S_\eta(0)\bm z_0
	+2\bm r_\eta^{\mathrm T}(0)\bm z_0+c_\eta(0).
	\label{eq:Psi_definition}
\end{align}

The cumulant-generating function $\mathcal K(s)$ in \eqref{eq:cgf} is then
\begin{align}
	\mathcal K(s)=s\Psi(1/s).
	\label{eq:K_from_Psi}
\end{align}

We can obtain the KL divergence $\mathcal D(s)$ from the corresponding exponentially tilted law, as:
\begin{align}
	\mathcal{D}(s)=s \mathcal K'(s)- \mathcal K(s).
	\label{eq:attained_KL}
\end{align}
Because $\mathcal D'(s)=s \mathcal K''(s) 	=s \mathrm{Var}_{\mathbb Q_s}(J)\ge 0$, we know $\mathcal D(s)$ is nondecreasing and is strictly increasing for nondegenerate $J$.

Using $s=1/\eta$, the dual problem \eqref{eq:dual} becomes
\begin{align}
  R_\rho(J)=\inf_{s>0}[( \mathcal K(s)+\rho)/s].
\end{align}

The derivative of the objective has the sign of $\mathcal D(s)-\rho$. Hence, when $\mathcal D(s)$ reaches the prescribed KL radius $\rho$, the corresponding $s$ is the unique optimizer:
\begin{align}
	\mathcal D(s^\star)=\rho,\ \eta^\star=1/s^\star.
	\label{eq:KL_root}
\end{align}

We solve \eqref{eq:KL_root} using Brent's bracketed method, 
which is more robust than Newton's iteration. At each trial value of $s$, the Riccati ODEs \eqref{eq:Sode}--\eqref{eq:code} and their first-order tangent equations, which can be  obtained by differentiating \eqref{eq:Sode}--\eqref{eq:code} with respect to $s$, are integrated backward. They provide $ \mathcal K(s)$ and $ \mathcal K '(s)$ and hence $\mathcal D(s)$.
Brent's method updates the bracket using interpolation when reliable and bisection otherwise.

After convergence, the second-order tangent equations of \eqref{eq:Sode}--\eqref{eq:code} are evaluated to obtain $\mathcal K''(s^\star)$, which is the variance of $J$ under the least-favorable law. The corresponding mean follows from \eqref{eq:tilted_var}, and the least-favorable drift is recovered from \eqref{eq:vstar}--\eqref{eq:affine_v}. 
The overall procedure is given in Algorithm \ref{alg:druq}.

\begin{algorithm}[tb]
	\caption{Path-space DR-UQ for linear-quadratic assessment}
	\label{alg:druq}
	\begin{algorithmic}[1] \small
		\REQUIRE Model matrices $\bm F$, $\bm f$, and $\bm G$;
		quadratic performance coefficients; $\bm z_0$, $T$, $\rho$;
		tolerances $\epsilon_D$ and $\epsilon_s$
		\STATE Form the quadratic rate and terminal functions
		\eqref{eq:ell}--\eqref{eq:g}; construct an initial bracket
		$[s_{\mathrm L},s_{\mathrm U}]$
		such that $(D(s_{\mathrm L})-\rho)(D(s_{\mathrm U})-\rho)<0$.		\REPEAT
		\STATE Generate a trial value $s_k$ using Brent's interpolation
		\STATE Set $\eta_k=1/s_k$ and solve the Riccati ODEs
		\eqref{eq:Sode}--\eqref{eq:code} with their first-order tangent equations.
		\STATE Evaluate $K(s_k)$, $K'(s_k)$, and $D(s_k)-\rho$
		
		\STATE Update $[s_{\mathrm L},s_{\mathrm U}]$ according to
		the sign of $D(s_k)-\rho$ while preserving the root bracket
		\UNTIL{$|D(s_k)-\rho|\le\epsilon_D$ or
			$|s_{\mathrm U}-s_{\mathrm L}|
			\le\epsilon_s\max(1,|s_k|)$}
		\STATE Set $s^\star=s_k$ and $\eta^\star=1/s^\star$; solve the Riccati and tangent equations to obtain $K'(s^\star)$ and $K''(s^\star)$
		\STATE Recover the least-favorable drift \eqref{eq:vstar}--\eqref{eq:wcprocess} when required.
		\RETURN $\eta^\star$,
		$K'(s^\star)$, $K''(s^\star)$, and the least-favorable drift
	\end{algorithmic}
\end{algorithm}

\subsection{Equivalent-Covariance Approximation for State-Dependent or Nonlinear Diffusion}
\label{sec:nonlinear_solver}

To accommodate state-dependent diffusion, we retain the same augmented-state formulation and modify only the diffusion term. The resulting dynamics are
\begin{gather}
	d\bm{z}(t)=\left[\bm{F}(t)\bm{z}(t)+\bm{f}(t)\right]dt
	+\bm{G}(t,\bm{z}(t))d\bm{W}_t, \label{eq:nonlinear_z}
\end{gather}
and $\bm{A}(t,\bm{z})=\bm{G}(t,\bm{z}) \bm{G}^{\mathrm{T}}(t,\bm{z}) $ becomes state dependent.

The path-space KL formulation in Section \ref{sec:druq} remains valid because the nominal and perturbed dynamics share the same diffusion function and differ only through the drift perturbation $\bm{G}(t,\bm{z})\bm{v}(t)$. However, state dependence in $\bm A$ makes the diffusion terms in \eqref{eq:HJ} generally nonquadratic. Proposition \ref{prop:riccati} therefore no longer applies exactly.

To address this issue, we approximate the state-dependent covariance by its expectation under the nominal law:
\begin{align}
	\bar{\bm{A}}(t)
	=\E_{\Prob_0}[\bm{A}(t,\bm{z}(t))]. \label{eq:abar}
\end{align}

Because the drift in \eqref{eq:nonlinear_z} is affine, the nominal state mean $\bar{\bm z}$ and covariance $\bm\Sigma$ satisfy
\begin{gather}
	\dot{\bar{\bm{z}}}(t)=\bm{F}(t)\bar{\bm{z}}(t)+\bm{f}(t), \label{eq:nl_m}\\
	\dot{\bm{\Sigma}}(t)=\bm{F}(t)\bm{\Sigma}(t)+\bm{\Sigma}(t)\bm{F}^{\mathrm{T}}(t)+\bar{\bm{A}}(t). \label{eq:nl_P}
\end{gather}
These moment equations are exact when the expectation in
\eqref{eq:abar} is evaluated exactly.

Let $\bar{\bm{\xi}}$ and $\bm{\Sigma}_{\xi\xi}$ denote the renewable mean and covariance extracted from $\bar{\bm{z}}$ and $\bm \Sigma$. We can use a symmetric sigma-point rule to approximate \eqref{eq:abar}, as
\begin{align}
	\bar{\bm{A}}(t)
	\approx\sum\nolimits_{i=1}^{N_{\text{s}}}w_i
	\bm{A}\!\left(t,
	\begin{bmatrix}\bar{\bm{x}}^{\mathrm{T}},\bm{\xi}_i^{\mathrm{T}}(t)
	\end{bmatrix}^{\mathrm{T}}\right), \label{eq:gh}
\end{align}
where $\bm{\xi}_i=\bar{\bm{\xi}}+\bm{L}_{\xi}\bm{c}_i$; $\bm{L}_{\xi}\bm{L}_{\xi}^{\mathrm{T}}=\bm{\Sigma}_{\xi\xi}$; $\{\bm{c}_i,w_i\}$ are the sigma points and weights \cite{ArasaratnamHaykin2009}. 

At each forward time step, the current renewable moments generate the
sigma points used to evaluate $\bar{\bm A}(t)$, after which
\eqref{eq:nl_m}--\eqref{eq:nl_P} are advanced. The resulting
time-varying $\bar{\bm A}(t)$ replaces the constant diffusion
covariance in Algorithm \ref{alg:druq}, yielding an
equivalent-covariance approximation of the robust SAF and its
associated statistics. The approximation is most accurate when
$\bm A(t,\bm\xi)$ varies moderately over the states reached by the
nominal process.

The general formulation in \eqref{eq:perturbed}--\eqref{eq:HJ} also permits a nonlinear drift $\bm b_0(t,\bm z)$. For computation, this drift may be replaced locally by an 
affine model whose coefficients are estimated using sigma points. Higher-order Feynman-Kac expansions \cite{Chen2019AGC} may be applied when the local approximation is insufficient. Due to the space limit, we will not elaborate further.

\section{Case Studies}
\label{sec:cases}

\subsection{Case Settings}

Two cases are used to validate the proposed path-space DR-UQ framework. Case A uses a single-area system to illustrate how drift ambiguity changes the renewable path law and propagates to AGC performance. Case B uses the IEEE 118-bus two-area system with six 
wind farms to evaluate the method under multidimensional Gaussian and non-Gaussian uncertainties.

Monte Carlo simulations (MCs) with $N_\text{MC}=10{,}000$ are used as benchmarks. \emph{MCs-Nominal} evaluates the nominal stochastic input model; \emph{MCs-Worst} simulates the least-favorable drift recovered by DR-UQ and verifies the resulting probability law; \emph{MCs-Primal} independently searches a restricted family of causal drift perturbations and therefore provides a feasible lower bound, as detailed in Appendix \ref{app:mcs_validation}. The expected ordering is
\begin{gather}
	\widehat J_{\text{Primal}}\leq \mathcal R_\rho(J) \approx \widehat J_{\text{Worst}}. \label{eq:case_validation_order}
\end{gather}

All computations are performed using \emph{Python 3.14.6} on a desktop with an \emph{Intel Core i7-12700K} CPU and 32~GB RAM. The principal KL radii of the path-space ambiguity sets are $\rho=0.10$ in Case A and $\rho=0.20$ in Case B. 
The selected KL radii represent different levels of stochastic-process-model uncertainty for stress testing; in practice, $\rho$ can be calibrated using historical data.

\begin{table}[!t]
	\centering
	\caption{Parameters of the Single-Area AGC System in Case A}\vspace{-4.5pt}
	\label{tab:single_params}\footnotesize
	\begin{tabular}{ccc}
		\toprule
		Parameter & Symbol & Value\\
		\midrule
		Equivalent inertia & $M$ & 0.1667 \\
		Damping coefficient & $D$ & 0.015 \\
		Droop & $R$ & 3.0\\
		Governor/turbine constants & $T_{\text{g}}/T_{\text{t}}$ & 0.08/0.40 \\
		PI gains & $K_{\text{P}}$/$K_{\text{I}}$ & 0.10/0.01\\
		Frequency bias & $\beta$ & 1.0\\
		\bottomrule
	\end{tabular}
\end{table}

\subsection{Case A: Single-Area System with Gaussian Injection}
\label{sec:single_case}

Table \ref{tab:single_params} lists the parameters of the single-area system. Because the system has no tie line, the assessment functional is set as $J=1000 \int_0^T(\beta\Delta f(t))^2dt$  over a horizon of $T=100$ s.
The stochastic injection follows the Ornstein-Uhlenbeck (OU) process
$d\xi=-\alpha\xi dt+\sigma_{\xi}dW_t$, with $\alpha=0.25$ and $\sigma_\xi=0.020$. This process has a Gaussian stationary distribution and an exponential autocorrelation function (ACF).

\subsubsection{Physical interpretation of drift ambiguity on the stochastic excitations}

Consider the scalar OU family
\begin{align}
	d\xi=-\alpha(\xi-\mu_{\infty})dt+\sigma_{\xi}dW_t, \label{eq:ou_variant}
\end{align}
whose stationary distribution and normalized ACF are
$\xi_{\infty} \sim\mathcal N\! (\mu_{\infty},{\sigma_{\xi}^2}/{(2\alpha)} )$ and $R_{\xi}(\tau)=\exp(-\alpha|\tau|)$.

\begin{figure}[!t]
	\centering
	\includegraphics[scale=1.1]{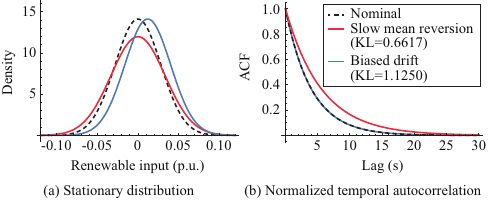}\vspace{-4.5pt}
	\caption{Effect of drift misspecification on the stationary distribution and ACF of the OU stochastic excitation.}
	\label{fig:single_process}
\end{figure}

Fig. \ref{fig:single_process} compares the stationary distributions and normalized ACFs of the nominal model $(\alpha,\mu_\infty)=(0.25,0)$, a slower model $(0.18,0)$, and a biased model $(0.25,0.012)$. Slower mean reversion increases the stationary standard deviation from 0.0283 to 0.0333 and the 5-s ACF from 0.2865 to 0.4066. The biased model preserves the nominal variance and ACF but shifts the stationary mean to 0.012.

Over the 100-s horizon and from the same initial condition, the slow and biased models have path-space KL divergences of 0.6617 and 1.1250 from the nominal model, respectively, according to \eqref{eq:klenergy}. 
These examples show that path-space KL provides a single measure of the overall trajectory-law deviation caused by changes in bias, persistence, and dispersion. To make these effects visible, both illustrative models are deliberately chosen outside the ambiguity set with $\rho=0.10$. 

Note that these two models represent only selected parametric errors.
A general drift perturbation may vary with both time and state and need not remain within the two-parameter OU family in \eqref{eq:ou_variant}. Consequently, parametric stress tests and
the MCs-Primal search examine only subsets of the model errors
covered by the path-law ambiguity set. This distinction motivates the path-law formulation in Section \ref{sec:klset}.

\begin{table}[!t]
	\centering
	\caption{Uncertainty Quantification Results of the Single-Area System}\vspace{-4.5pt} \footnotesize
	\label{tab:single_validation}
	\begin{tabular}{ccccc}
		\toprule
		Method & $\rho$ & Mean & Std. & Time (s)\\
		\midrule
		Analytical-Nominal & 0 & 420.128 & 99.512 & $-$  \\
		MCs-Nominal & 0 & 420.398 & 100.691 & 14.64\\
		\midrule
		Proposed DR-UQ & 0.10 & 467.237 & 118.121 & \bf3.43\\
		MCs-Worst & 0.10 & 467.606 & 119.495 & 19.31\\
		MCs-Primal & 0.10 & 465.217 & 113.950 & 17.58\\
		\bottomrule
	\end{tabular}
\end{table}

\begin{table}[!t]
	\centering\footnotesize
	\caption{Uncertainty Assessment of ACE-Energy in the Single-Area System with Different KL Radius}\vspace{-4.5pt}
	\label{tab:single_rho}
	\begin{tabular}{cccc}
		\toprule
		KL radius $\rho$ & Worst-case multiplier $  \eta^{\star}$ & $\E_{\Qrob^{\star}}[J]$ & $\text{Std}_{\Qrob^{\star}}(J)$\\
		\midrule
		0 & $-$ & 420.128 & 99.512\\
		0.05 & 340.789 & 452.887 & 112.306\\
		0.10 & 248.987 & 467.237 & 118.121\\
		0.20 & 184.332 & 488.345 & 126.900\\
		\bottomrule
	\end{tabular}
\end{table}

\subsubsection{Validation of the proposed DR-UQ method}

Table \ref{tab:single_validation} validates the nominal and DR-UQ results against analytical and Monte Carlo benchmarks. Under the nominal model $(\alpha,\mu_\infty)=(0.25,0)$, the analytical mean and standard deviation are 420.128 and 99.512. MCs-Nominal gives 420.398 and 100.691, corresponding to relative errors of 0.06\% and 1.18\%.

At $\rho=0.10$, DR-UQ gives a worst-case mean of 467.237 and a standard deviation of 118.121 under the same least-favorable law. Relative to the nominal analytical values, they increase by 11.21\% and 18.70\%, respectively, showing that stochastic-process model uncertainty can materially increase both the expected accumulated ACE energy and its dispersion.

Monte Carlo simulation using the recovered drift gives a mean of
467.606 and a standard deviation of 119.495, differing from the
DR-UQ results by only 0.08\% and 1.16\%, respectively. The estimated
KL divergence is 0.1001, confirming that the recovered
least-favorable law uses nearly the full KL budget of $\rho=0.10$.
MCs-Primal gives a feasible mean of 465.217, 0.43\% below the DR-UQ
result, and a standard deviation of 113.950. Because it searches only
a restricted family of drift perturbations, its mean provides a lower
bound on the unrestricted worst-case value, consistent with
\eqref{eq:case_validation_order}.

The proposed method is also computationally efficient. Algorithm \ref{alg:druq}  requires only 10 backward ODE integrations and completes in 3.43 s, approximately 5.6 and 5.1 times faster than MCS-Worst and MCS-Primal, respectively.


\subsubsection{Sensitivity analysis on KL radius}

Table \ref{tab:single_rho} reports the least-favorable mean and standard deviation for different KL radii. As $\rho$ increases, the ambiguity set expands, and the worst-case expected ACE energy rises from 420.128 under the nominal law to 488.345 at $\rho=0.20$. Meanwhile, $\eta^\star$ decreases, reflecting a lower penalty for departure from the nominal law. The standard deviation under the same least-favorable law also increases. These results show that a larger uncertainty budget reveals greater potential degradation in AGC performance and greater variability under the least-favorable law.

\subsection{Case B: IEEE 118-Bus Two-Area System with Six Gaussian or Non-Gaussian Wind Injections}
\label{sec:ieee118_matched}

\begin{figure}[!t]
	\centering
	\includegraphics[width=3.5in]{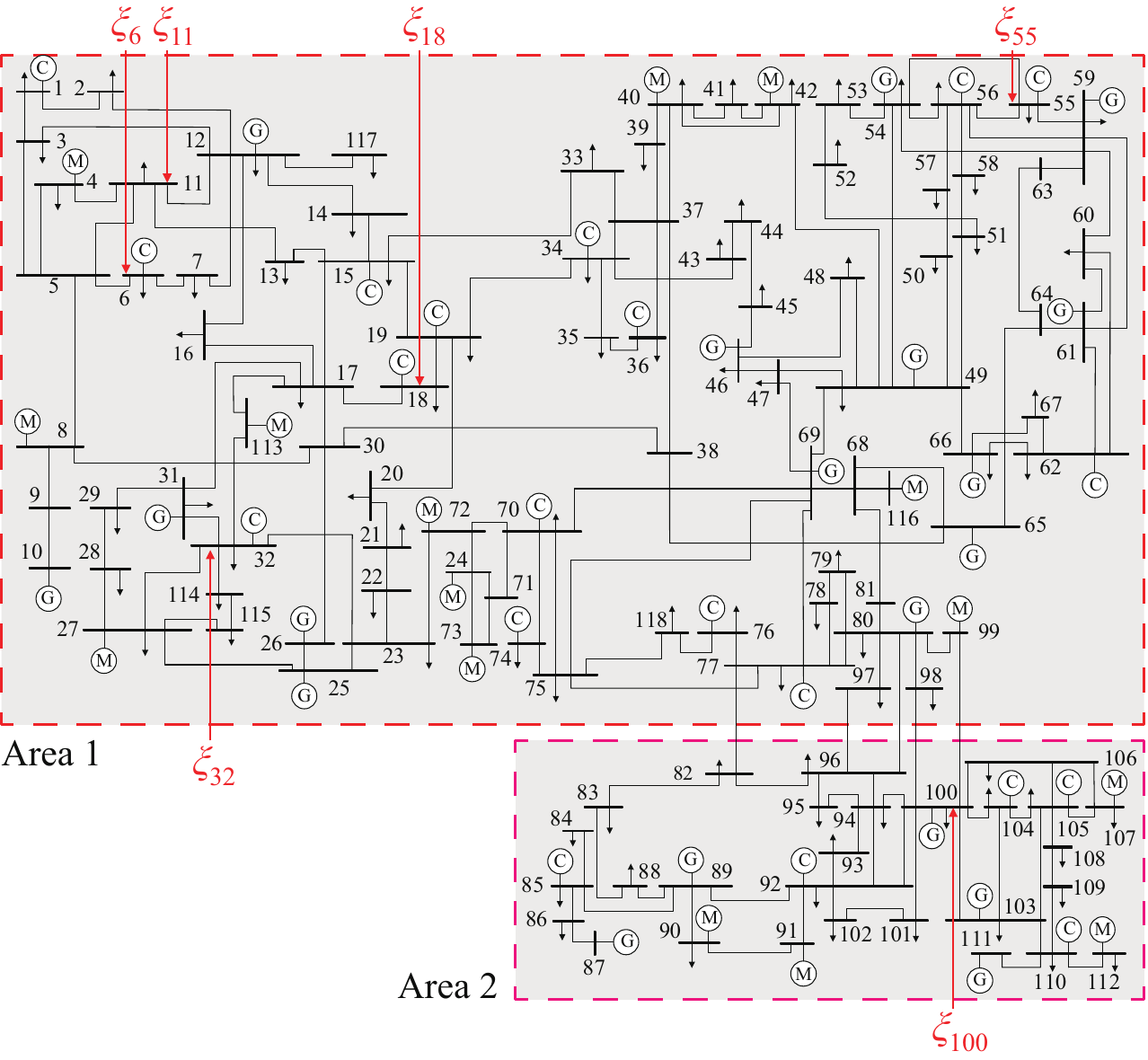}\vspace{-6.5pt}
	\caption{Diagram of the IEEE 118-bus two-area system with six wind injections.}
	\label{fig:sys118}
\end{figure}

The IEEE 118-bus system contains 19 generators, 35 synchronous condensers, and 186 branches, with parameters taken from \cite{sys118} and \cite{Chen2019AGC}. The system base power is 100 MVA and the network is divided into two control areas, as shown in Fig. \ref{fig:sys118}. Six 200-MW wind farms are connected at buses 6, 11, 18, 32, 55, and 100. Each area uses a PI-based AGC controller with proportional and integral gains of 0.3 and 0.1. Regulation commands are allocated among participating generators in proportion to their capacities.

The wind injections are modeled as $\bm{P}(t)=\bm{P}_0+\bm{\xi}(t)$, where $\bm{P}_0$ is the operating-point value. For the non-Gaussian case, $\bm{\xi}(t) \in \mathbb{R}^6$ follows the correlated vector Jacobi diffusion process:
\begin{align}
	d\bm{\xi}(t) &=	-	\bm{\xi}(t) dt
	\label{eq:6beta} \\
	& + \left[ \begin{array}{cccccc}
		s_1 & 0 & 0 & 0 & 0 & 0  \\
		0.326 s_2 &  0.945 s_2 & 0 & 0 & 0 & 0  \\
		0.216 s_3 & 0.381 s_3 &  0.899 s_3 & 0 & 0 & 0  \\
		0 & 0 & 0 &  s_4 & 0 & 0  \\
		0 & 0 & 0 & 0 & s_5  & 0  \\
		0 & 0 & 0 & 0 & 0 &  s_6  \\
	\end{array}  \right]
	d \bm{W}_t, \notag
\end{align}
\noindent
where $s_i=\sqrt{0.015-\xi_i^2}$. Each component has a stationary Beta distribution on $[-\sqrt{0.015},\sqrt{0.015}]$, with zero mean, variance 0.005, and an exponential ACF.
For comparison, we also adopt a 6-dimensional Gaussian process:
\begin{align}
	d\bm{\xi}(t) = -\bm{\xi}(t) dt  + 0.1 \bm {L}_\xi
	d \bm{W}_t  \label{eq:6ou}
\end{align}
with $\bm{C}_\xi  = \bm {L}_\xi\bm {L}_\xi^{\mathrm{T}}$, where $\bm{C}_\xi$ is the target stationary correlation matrix of wind power deviations:
\begin{align}
	\bm{C}_\xi = \left[ \begin{array}{cccccc}
		1 & 0.3 & 0.2 & 0 & 0 & 0  \\
		0.3 &  1 & 0.4 & 0 & 0 & 0  \\
		0.2 & 0.4  & 1 & 0 & 0 & 0  \\
		0 & 0 & 0 &  1 & 0 & 0  \\
		0 & 0 & 0 & 0 & 1  & 0  \\
		0 & 0 & 0 & 0 & 0 &  1  \\
	\end{array}  \right]. \label{eq:targetcor}
\end{align}
The coefficients in \eqref{eq:6beta} are calibrated so that the stationary correlations of the Jacobi diffusion process match the target \eqref{eq:targetcor}. The two models thus have the same marginal variance, spatial correlations, and normalized ACF, and hence the same second-order spatiotemporal statistics. They differ in their marginal distributions and higher-order
path statistics.

We use the following composite AGC functional:
\begin{align}
	J={}&\int_0^T\lambda_{\text{ACE}}(e_{\text{A}}^2+e_{\text{B}}^2)dt
	+\int_0^T\lambda_{\text{U}}(u_{\text{A}}^2+u_{\text{B}}^2)dt\notag\\
	&+\mu_{\text{ACE}}[e_{\text{A}}^2(T)+e_{\text{B}}^2(T)], \label{eq:ieee_objective}
\end{align}
where $\lambda_{\text{ACE}}=1000$, $\lambda_{\text{U}}=7000$, and $\mu_{\text{ACE}}=5000$. The main evaluation horizon is 60 s, while CPS2 is evaluated separately over a ten-minute window.

\subsubsection{DR-UQ results with Gaussian injections}

\begin{figure}[!t]
	\centering
	\includegraphics[scale=1.1]{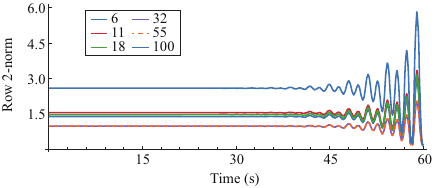}\vspace{-4.5pt}
	\caption{Time-varying row norms of the state-feedback gain $\bm G\bm K_v^{\star}$ in the drift perturbation recovered under the least-favorable law.}
	\label{fig:ieee_drift}
   \vspace{-1pt}
\end{figure}

Table \ref{tab:uq118guassian} compares the nominal result with the least-favorable assessment at $\rho=0.20$ and the two MCs benchmarks.
Fig. \ref{fig:ieee_drift} shows the row norms of the recovered drift gain $\bm G\bm K_v^{\star}$. The recovered drift perturbation varies over time and across wind farms. As can be seen, the wind farm at bus 100 contributes most to the deterioration of performance functional \eqref{eq:ieee_objective}. The gain magnitude increases near the terminal time, reflecting the terminal penalty.

The mean and standard deviation obtained by DR-UQ differ from MCs-Worst by only 0.28\% and 0.03\%, respectively. The empirical KL divergence is 0.19966, close to the prescribed radius of 0.20. 
MCs-Primal gives a feasible mean 7.80\% below DR-UQ, consistent with its restricted parameterization, which explores only a subset of the admissible drift perturbations.
The proposed method is 8.2 and 28.0 times faster than MCs-Worst and MCs-Primal.

Table \ref{tab:gaussianperformance} reports additional performance statistics evaluated under the same path law recovered for the composite metric in \eqref{eq:ieee_objective}. 
The close agreement for frequency and tie-line deviations, and CPS1 confirms that the recovered path law propagates uncertainty beyond the objective in \eqref{eq:ieee_objective}.

\begin{table}[!t]
	\centering
	\caption{Uncertainty Quantification Results of the IEEE 118-Bus System with Six Gaussian Wind Inputs}\vspace{-4.5pt}
	\label{tab:uq118guassian}
	\begin{tabular}{ccccc}
		\toprule
		Method & \tabincell{c}{KL radius} & \tabincell{c}{Mean}  & \tabincell{c}{Std. dev.}  & Time (s)\\
		\midrule
		MCs-Nominal  & 0 & 16067.38 & 4551.31 & 19.08\\
		\midrule
		Proposed DR-UQ & 0.20 & 19208.12 & 6052.63 & \bf 2.80\\
		MCs-Worst & 0.20 & 19154.49 & 6054.26 & 22.93\\
		MCs-Primal  & 0.20 & 17709.82 & 5312.99 & 78.26\\
		\bottomrule
	\end{tabular}
	\vspace{8pt}
	\centering
	\caption{AGC Performance Statistics Under the Nominal Gaussian and
		Perturbed Path Laws}\vspace{-4.5pt}
	\label{tab:gaussianperformance}
	\begin{tabular}{cccccc}
		\toprule
		\multicolumn{2}{c}{\multirow{2}{*}{\vspace{-6pt}AGC quantity}}
		& \multirow{2}{*}{\vspace{-6pt}\tabincell{c}{MCs-\\Nominal}}
		& \multicolumn{3}{c}{Perturbed-law assessment}\\
		\cmidrule(lr){4-6}
		& &  & \hspace{-3pt}DR-UQ\hspace{-3pt} &\hspace{-3pt}MCs-Worst\hspace{-3pt} & \hspace{-3pt}MCs-Primal\hspace{-3pt} \\
		\midrule
		\multirow{6}{*}{{\tabincell{c}{Std.\\dev.}}}\hspace{-6pt}
		& $\Delta f_\text{CoI}$ (Hz)\hspace{-3pt} & 0.00145 & 0.00144 & 0.00144 & 0.00146\\
		& $\Delta P_{77-82}$ (p.u.)\hspace{-3pt} & 0.06853 & 0.07888 & 0.07852 & 0.07304\\
		& $\Delta P_{80-96}$ (p.u.)\hspace{-3pt} & 0.03212 & 0.03697 & 0.03680 & 0.03423\\
		& $\Delta P_{96-97}$ (p.u.)\hspace{-3pt} & 0.06605 & 0.07603 & 0.07568 & 0.07040\\
		& $\Delta P_{98-100}$ (p.u.)\hspace{-3pt} & 0.03266 & 0.03759 & 0.03742 & 0.03481\\
		& $\Delta P_{99-100}$ (p.u.)\hspace{-3pt} & 0.07190 & 0.08276 & 0.08238 & 0.07663\\
		\midrule
		\multicolumn{2}{c}{CPS1-1 ($\times10^{-7}$)} & 9.831 & 10.694 & 10.918 & 10.608 \\
		\multicolumn{2}{c}{CPS1-2 ($\times10^{-7}$)} & $-$3.771 & $-$4.572 & $-$4.847 & $-$4.368 \\
		\bottomrule
	\end{tabular}
	\vspace{-0pt}
\end{table}

\subsubsection{DR-UQ results with Jacobi injections}
\label{sec:nonlinear_results}


Replacing the Gaussian inputs with the Jacobi diffusion \eqref{eq:6beta} requires the approximation in Section \ref{sec:nonlinear_solver}. 
As shown in Table \ref{tab:uq118beta}, the DR-UQ mean is 2.04\% higher than the MCS-Worst mean, while its standard deviation is 5.79\% higher.
The path law induced by the recovered drift has an empirical KL divergence of 0.18513, slightly below the prescribed budget of 0.20. These results indicate that the approximation remains accurate for the mean but introduces a slightly larger error in the dispersion estimate.

Although the Gaussian and Jacobi input models have matched second-order spatiotemporal statistics, the Jacobi MCs-Nominal standard deviation of \eqref{eq:ieee_objective} is 4418.60, 2.92\% lower than the Gaussian value of 4551.31. This difference is consistent with the dependence of the variance of a quadratic path functional on fourth-order statistics, which are not determined by the matched variance, ACF, and spatial correlations.



MCs-Primal gives a feasible mean of 17563.60 with an empirical KL divergence of 0.19818. Its mean is 9.43\% below DR-UQ and also below the MCs-Worst value of 19004.60,
consistent with the expected ordering in \eqref{eq:case_validation_order}. Because the equivalent-covariance procedure approximates the original state-dependent diffusion, its DR-UQ result is not guaranteed to be a strict upper bound over all admissible path laws.

Table \ref{tab:betaperformance} reports additional AGC statistics under the same path laws obtained in evaluating \eqref{eq:ieee_objective}. 
Across all reported quantities, the relative differences between DR-UQ and MCs-Worst are at most 2.32\%. For the frequency and tie-line deviations, the maximum difference is 1.36\%. This agreement is stronger than that for the standard deviation of \eqref{eq:ieee_objective}, consistent with the greater sensitivity of the latter to higher-order path statistics.


\begin{table}[!t]
	\centering
	\caption{Uncertainty Quantification Results of the IEEE 118-Bus System with Six Jacobi Wind Inputs}\vspace{-4.5pt}
	\label{tab:uq118beta}
	\begin{tabular}{ccccc}
		\toprule
		Method & KL radius & Mean & Std. dev. & Time (s)\\
		\midrule
		MCs-Nominal & 0 & 16231.27 & 4418.60 & 44.79\\
		\midrule
		Proposed DR-UQ  & 0.20 & 19392.89 & 6102.63 & \bf2.90\\
		MCs-Worst & 0.20 & 19004.60 & 5768.85 & 47.23\\
		MCs-Primal& 0.20 & 17563.60 & 5143.98 & 91.24\\
		\bottomrule
	\end{tabular}
	\vspace{8pt}
	\centering
	\caption{Sixty-Second AGC Statistics Under the Nominal Jacobi and Perturbed Path
		Laws}\vspace{-4.5pt}
	\label{tab:betaperformance}
	\begin{tabular}{cccccc}
		\toprule
		\multicolumn{2}{c}{\multirow{2}{*}{\vspace{-6pt}AGC quantity}}
		& \multirow{2}{*}{\vspace{-6pt}\tabincell{c}{MCs-\\Nominal}}
		& \multicolumn{3}{c}{Perturbed-law assessment}\\
		\cmidrule(lr){4-6}
		& &  & \hspace{-3pt}DR-UQ\hspace{-3pt} &\hspace{-3pt}MCs-Worst\hspace{-3pt} & \hspace{-3pt}MCs-Primal\hspace{-3pt} \\
		\midrule
		\multirow{6}{*}{{\tabincell{c}{Std.\\dev.}}}\hspace{-6pt}
		& $\Delta f_\text{CoI}$ (Hz)\hspace{-3pt}& 0.00148 & 0.00145 & 0.00147 & 0.00145 \\
		& $\Delta P_{77-82}$ (p.u.)\hspace{-3pt} & 0.06838 & 0.07911 & 0.07886 & 0.07229 \\
		& $\Delta P_{80-96}$ (p.u.)\hspace{-3pt}  & 0.03205 & 0.03708 & 0.03696 & 0.03388\\
		& $\Delta P_{96-97}$ (p.u.)\hspace{-3pt} & 0.06591 & 0.07625 & 0.07600 & 0.06968 \\
		& $\Delta P_{98-100}$ (p.u.)\hspace{-3pt} &  0.03259 & 0.03770 & 0.03758 & 0.03445 \\
		& $\Delta P_{99-100}$ (p.u.)\hspace{-3pt} & 0.07175 & 0.08300 & 0.08274 & 0.07585\\
		\midrule
		\multicolumn{2}{c}{CPS1-1 ($\times10^{-7}$)} & 10.396 & 10.936 & 11.113 & 10.375  \\
		\multicolumn{2}{c}{CPS1-2 ($\times10^{-7}$)} & $-$4.147 & $-$4.707 & $-$4.819 & $-$4.250 \\
		\bottomrule
	\end{tabular}
\end{table}

\begin{figure}[t]
	\centering
	\includegraphics[scale=1.1]{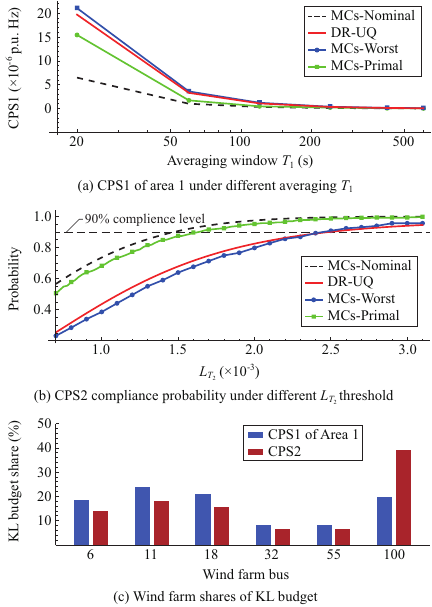}\vspace{-4.5pt}
	\caption{
	Metric-specific path-space DR-UQ results under Jacobi wind injections.}
	\label{fig:time}
\end{figure}

Fig. ~\ref{fig:time} further illustrates the effects of path-law ambiguity across different AGC metrics and timescales. For the CPS1- and CPS2-related metrics, DR-UQ is performed separately to find the metric-specific worst case. The DR-UQ estimates agree closely with MCS-Worst, while both the DR-UQ estimates and MCS-Worst results are consistently more adverse than the nominal assessment. The CPS1-related model risk is most pronounced over short averaging windows and decreases as $T_1$ increases. For CPS2, path-law ambiguity substantially reduces compliance at tight thresholds and shifts the 0.90 compliance level to a larger $L_{T_2}$. The source-wise KL allocation is also metric-dependent. The wind farms at buses 11 and 18 contribute strongly to CPS1 risk, whereas bus 100 dominates CPS2. These results demonstrate that trajectory-level model risk depends on both the performance metric and assessment timescale.

\section{Conclusion}
\label{sec:conclusion}

This paper develops a path-space DR-UQ framework for assessing AGC performance when the stochastic process model of renewable injections is uncertain. The framework represents model ambiguity through a KL neighborhood of complete trajectory laws, evaluates the adverse mean and dispersion of AGC metrics, and recovers the renewable drift patterns responsible for performance deterioration. 
The main findings are as follows:


\begin{enumerate}
	\item AGC model risk arises at the trajectory level. Matching marginal distributions or second-order statistics alone may still produce inaccurate performance assessments because temporal persistence, cross-source dependence, and higher-order behavior also matter.

	\item A scalar KL budget can induce coordinated drift perturbations that
vary across sources, states, and time. Stress tests based only on
constant biases or a few uncertain SDE parameters may therefore miss
more adverse process evolutions.

 	\item 
 	The least-favorable process law and its source-wise pattern depend on the AGC metric and assessment time scale.
 	Model-risk assessment should therefore consider frequency, interchange, and compliance metrics rather than rely on a single indicator.
\end{enumerate}


Future work will extend the ambiguity set to accommodate model errors in the diffusion function. The framework will also be integrated with security-constrained operational assessment and decision-making under trajectory-level model risk.

\appendices
\section{Proof of Proposition \ref{prop:riccati}}
\label{app:riccati_derivation}

\setcounter{figure}{0}
\renewcommand{\thefigure}{A\arabic{figure}}
\setcounter{table}{0}
\renewcommand{\thetable}{A\arabic{table}}
\setcounter{equation}{0}
\renewcommand{\theequation}{A\arabic{equation}}

For \eqref{eq:quadraticV}, we have
\begin{align}
	\nabla_{\bm z} \mathcal V_\eta=2\bm S_\eta\bm z+2\bm r_\eta,\ \text{and} \
	\nabla_{\bm z}^2 \mathcal V_\eta=2\bm S_\eta. \label{eq:quadgrad}
\end{align}

Substitution of \eqref{eq:quadgrad} into \eqref{eq:HJ} yields
\begin{align}
	-\partial_t \mathcal V_\eta={}&\ell
	+2(\bm F\bm z+\bm f)^{\mathrm{T}}(\bm S_\eta\bm z+\bm r_\eta) + tr(\bm G\bm G^{\mathrm{T}}\bm S_\eta)\notag\\
	&+\frac{2}{\eta}(\bm S_\eta\bm z+\bm r_\eta)^{\mathrm{T}}
	\bm G\bm G^{\mathrm{T}}(\bm S_\eta\bm z+\bm r_\eta). \label{eq:quadratic_substitution}
\end{align}

Matching the quadratic, linear, and constant coefficients of $\bm z$ yields \eqref{eq:Sode}--\eqref{eq:code}. Matching the terminal function gives
$\bm S_\eta(T)=\bm H_T$,
$\bm r_\eta(T)=\bm h_T$, and
$c_\eta(T)=h_{T,0}$. The Feynman-Kac formula then gives \eqref{eq:Psi}, and substitution into \eqref{eq:dual} leads to \eqref{eq:mainresult}.

%
%

\section{Independent Monte Carlo Validation}
\label{app:mcs_validation}

\setcounter{figure}{0}
\renewcommand{\thefigure}{B\arabic{figure}}
\setcounter{table}{0}
\renewcommand{\thetable}{B\arabic{table}}
\setcounter{equation}{0}
\renewcommand{\theequation}{B\arabic{equation}}


For an independent primal Monte Carlo benchmark, denoted MCs-Primal in Section \ref{sec:cases}, the drift perturbation is restricted to
\begin{gather}
	\bm v_{a,\phi}(t)=a[\cos\phi\,\bm\psi_{\xi}(t)
	+\sin\phi\,\bm\psi_e(t)], \label{eq:primal_policy}
\end{gather}
where $a\ge0$; $\bm\psi_{\xi}$ and $\bm\psi_e$ are bounded features of $\bm{\xi}$ and local ACE $e$. Feasibility is evaluated from
\begin{gather}
	\hspace{-6pt}\widehat {\mathcal D}_E(a,\phi)
	=\frac{1}{2N_{\text{MC}}}\sum_{r,k}\|\bm v_{a,\phi}(t_k,\bm z_k^{(r)})\|_2^2\Delta t, \label{eq:primal_energy_kl} \\
	\hspace{12pt}\widehat  {\mathcal D}_L
	=\frac{1}{N_{\text{MC}}}\sum_{r,k}\left[
	\sqrt{\Delta t}\,\bm v_{r,k}^{\mathrm{T}}\bm\epsilon_{r,k}
	+\frac{1}{2}\Delta t\|\bm v_{r,k}\|_2^2\right], \label{eq:primal_llr_kl}
\end{gather}
where $\bm\epsilon_{r,k}$ is the simulated standard-normal innovation under the admissible law.

\section*{Acknowledgment}


The authors used OpenAI ChatGPT (GPT-5.6 Thinking) to assist in checking selected mathematical expressions and refining the presentation in Sections III and IV. All outputs were independently verified and revised by the authors, who take full responsibility for the accuracy and integrity of the article.




\bibliographystyle{IEEEtran}
\bibliography{refs}

\end{document}